\documentclass[conference]{IEEEtran}
\IEEEoverridecommandlockouts
\usepackage{cite}
\usepackage{amsmath,amssymb,amsfonts}
\usepackage{bm}
\usepackage{mathrsfs}
\usepackage{algorithmic}
\usepackage{graphicx}
\usepackage{textcomp}
\usepackage{xcolor}
\usepackage{tikz, pgfplots}
\pgfplotsset{compat=1.18}
\usepackage{enumitem}
\usepackage{tikz,tikz-cd}

\def\BibTeX{{\rm B\kern-.05em{\sc i\kern-.025em b}\kern-.08em
    T\kern-.1667em\lower.7ex\hbox{E}\kern-.125emX}}

\begin{document}

\title{Bombe Codes: Generalized Polar Codes Over $\mathbb{Z}/r\mathbb{Z}$ \\
\thanks{This research was supported in part by the U.S. Department of Commerce’s National Telecommunications and Information Administration (NTIA) under the Public Wireless Supply Chain Innovation Fund Grant Program (Award 24-60-IF2415: ASPEN - Advanced Signal Processing Enhancement for Next-Generation Open Radio Units), administered by the National Institute of Standards and Technology.}
}

\author{
\IEEEauthorblockN{Angela Wroblewski, Leopold Bertholet, Connor Davis, Hanah Goetz, Chloe Makdad, \\ Carilyn Rumrill, Stephen Mackes, Daniel Chew, Matthew Robinson}
\IEEEauthorblockA{\textit{Rampart Communications}\\
Linthicum Heights, MD, USA \\
\{angie, lbertholet, connor, hgoetz, cmakdad, carrie, stephen, dchew, matt\}@rampartcommunications.com}
}

\maketitle

\begin{abstract}
Binary polar codes are known for their ability to achieve the capacity of binary-input memoryless channels. They can be extended to higher-order modulations via bit-interleaved coded modulation (BICM) or multilevel coding. Non-binary polar codes generalize traditional polar codes to larger alphabets, providing a new technique for integrating with larger modulation schemes. In this work, we follow the non-binary approach by presenting a framework for implementing polar codes over the cyclic group $\mathbb{Z}/r\mathbb{Z}$, which we term Bombe codes. The encoding and successive cancellation algorithms for traditional binary polar codes are generalized to Bombe codes, yielding a new approach to polar coding for modulation schemes of order $r$. Numerical results over the additive white Gaussian noise channel demonstrate that Bombe codes achieve error rate performance competitive with state-of-the-art 5G BICM polar codes.
\end{abstract}



\section{Introduction}

Polar codes, proposed by Ar{\i}kan, were the first explicit code construction proven to achieve the symmetric capacity of binary-input discrete memoryless channels (B-DMCs) \cite{5075875}. Through recursive channel polarization, synthetic channels asymptotically become perfectly reliable or perfectly unreliable. By assigning information bits to the most reliable channels and fixing the remaining ones to known values, polar codes approach capacity with an encoding and decoding complexity of order $O(N\log N)$ for block size $N$. These favorable properties led to their adoption in the 5G New Radio (NR) standard for control signaling \cite{etsi_ts_138212_v19_4_0}.

While Ar{\i}kan's original formulation of polar codes was restricted to binary alphabets, modern communication systems use higher-order modulation schemes to achieve greater spectral efficiency. This has motivated research into polar-coded modulation (PCM) which aims to integrate polar codes with these higher-order modulations. Previous work on PCM has demonstrated that polar codes can be effectively combined with both multilevel coding (MLC) and bit-interleaved coded modulation (BICM), achieving competitive performance with manageable complexity \cite{6600713}. However, binary PCM schemes suffer from a mismatch between the binary code alphabet and the higher order of larger constellations.

To overcome this mismatch, research has extended channel polarization to non-binary alphabets. Non-binary polar codes (NBPCs) generalize Ar{\i}kan's binary kernel matrix to $q$-ary alphabets defined over finite algebraic structures. A notable generalization is to finite fields $\text{GF}(q)$ for $q > 2$  \cite{6774879, 5513568, 5592755}. By performing operations directly over $\text{GF}(q)$, NBPCs can align code symbols with $q$-ary modulation, potentially improving finite-length performance.

Beyond finite fields, channel polarization can also be extended to alphabets with the structure of an abelian group. \c{S}a\c{s}o\u{g}lu et al. established that polarization over abelian groups depends on the algebraic structure of the input alphabet \cite{Sasoglu2012, sasoglutelatararikanpolararbitrary}. While linear transforms guarantee polarization for alphabets with prime order, composite alphabet sizes do not universally polarize under arbitrary linear kernels. 

Sahebi et al. and Park et al. demonstrated that some discrete channels over finite abelian groups can achieve capacity through multilevel polarization, overcoming the previously stated composite alphabet limitations \cite{sahebi2011multilevel, park2011multilevel}. In multilevel polarization, the synthetic channel capacities converge to intermediate reliable fixed points rather than binary extremes. Despite building a theoretical framework for understanding capacity achievement in discrete channels, the authors do not aim to provide a strategy for code construction, or experimental data demonstrating performance in an additive white Gaussian noise (AWGN) channel. Our contribution is to show for the first time that polar codes generalized over finite cyclic groups can achieve performance competitive with existing state-of-the-art coded modulations.


To that end, we introduce Bombe\footnote{Spelled like Turing's cryptanalytic machine from World War II.} codes, a novel approach to polar codes over the cyclic group $\mathbb{Z}/r \mathbb{Z}$ for $r=2^m$ and designed for use with modulations having $m$ bits per dimension. The group structure of Bombe codes thus aligns directly with the geometric structure of larger quadrature amplitude modulations (QAMs). We call the integer elements of $\mathbb{Z}/r\mathbb{Z}$ ``rits". In Section \ref{Preliminaries}, the foundations of binary polar codes are reviewed. The practical implementation of Bombe codes over a continuous channel is laid out in Section \ref{AWGN Bombe Implementation}. Numerical results are shown in Section \ref{Results} and directions for future work are outlined in Section \ref{Future Work}.


\section{Preliminaries} \label{Preliminaries}

\subsection{The Polar Transformation and Code Definition} \label{Polar Transformation and Code Definition}
Polar codes \cite{5075875} are based on the concept of channel polarization. Let $N=2^n$ denote the block length for $n \geq 1$ and let $K$ be the message length, yielding a code rate $R=K/N$. The fundamental kernel matrix is defined as
\begin{equation}
    F = \begin{bmatrix} 1 & 0 \\ 1 & 1 \end{bmatrix}.
    \label{eq: polar F mat}
\end{equation}

The $N \times N$ polar generator matrix is formed by taking the $n$-th Kronecker power of $\mathbf{F}$, denoted by 
\begin{equation}
    \mathbf{G}_N = \mathbf{F}^{\otimes n}.
    \label{eq:polar G mat}
\end{equation}

In channel polarization, $N$ independent physical channel uses $W$ are transformed into $N$ synthetic bit channels $W_N^{(i)}$ for $i \in \{0, \dots, N - 1\}$. These polarize towards either noise-free capacity or pure noise as $N \to \infty$ \cite{5075875}.

The bit indices $i \in \{0, \dots, N - 1\}$ are partitioned into two disjoint sets based on their synthetic reliability. The information set is a subset $\mathcal{I}$ of size $|\mathcal{I}| = K$. It contains the indices of the $K$ most reliable synthetic subchannels that are used to transmit data bits. The frozen set $\mathcal{F}$ is a subset of size $|\mathcal{F}| = N - K$ containing the remaining unreliable indices. These indices are set to predetermined values, typically zero.

\subsection{Polar Encoding} \label{Polar Encoding}

\subsubsection{Non-Systematic Encoding} \label{Polar Non Sys Encoding}
In non-systematic polar encoding, outlined in \cite{5075875}, an input vector $\mathbf{u} = (u_0, u_1, \dots, u_{N-1}) \in \mathbb{F}_2^N$ is constructed by placing the $K$-bit information vector $\mathbf{m} \in \mathbb{F}_2^K$ in $u_\mathcal{I}$ and setting the frozen set $u_{\mathcal{F}}=0$. The codeword vector  $\mathbf{x} = (x_0, x_1, \dots, x_{N-1}) \in \mathbb{F}_2^N$ is generated via matrix multiplication
\begin{equation}
    \mathbf{x} = \mathbf{u} \mathbf{G}_N.
    \label{eq: polar non sys encode}
\end{equation}

Because $\mathbf{G}_N$ mixes bits across indices, the original message bits $\mathbf{m}$ do not appear explicitly in the transmitted codeword $\mathbf{x}$.

\subsubsection{Systematic Encoding} \label{Polar Sys Encoding}
In \cite{5934670}, Ar{\i}kan outlines a systematic encoding algorithm for polar codes. In systematic polar coding, the message $\mathbf{m}$ appears directly in the codeword at indices specified by the information set $\mathcal{I}$. In other words, the resulting codeword has the feature $\mathbf{x_\mathcal{I}} = \mathbf{m}$. 

Although more than one method exists to systematically encode polar codes, the original algorithm involves solving a system of linear equations. Partitioning the encoding relation shown in (\ref{eq: polar non sys encode}) into information and frozen sets produces the following equations:

\begin{equation}
    \mathbf{x}_{\mathcal{I}} = \mathbf{u}_{\mathcal{I}} \mathbf{G}_{\mathcal{II}} \oplus \mathbf{u}_{\mathcal{F}} \mathbf{G}_{\mathcal{FI}}
    \label{eq: information}
\end{equation}

and 

\begin{equation}
    \mathbf{x}_{\mathcal{F}} = \mathbf{u}_{\mathcal{I}} \mathbf{G}_{\mathcal{IF}} \oplus \mathbf{u}_{\mathcal{F}} \mathbf{G}_{\mathcal{FF}},
    \label{eq: frozen}
\end{equation}

where $\mathbf{G}_{\mathcal{XY}}$ denotes the submatrix of $\mathbf{G}_N$ composed of rows indexed by $\mathcal{X}$ and columns indexed by $\mathcal{Y}$.

To achieve the desired feature of the systematic codeword, $\mathbf{u_\mathcal{F}}=0$ and $\mathbf{x_\mathcal{I}} = \mathbf{m}$ are substituted into Equation (\ref{eq: information}). Because $\mathbf{G}_N$ is lower triangular with all ones on its main diagonal, any principal submatrix $\mathbf{G}_N$ where $\mathcal{X} = \mathcal{Y}$ inherits this structure as well. This guarantees a unique solution for a given input message. The codeword bits in the frozen set indices $\mathbf{x}_{\mathcal{F}}$ are computed using the solution to (\ref{eq: information}) in Equation (\ref{eq: frozen}). Systematic polar codes achieve lower bit error rates (BER) than non-systematic codes while maintaining identical block error rates (BLER) \cite{5934670}.

\subsection{Polar Decoding} \label{Polar Decoding}

\subsubsection{Successive Cancellation (SC) Decoding} \label{Polar SC}
The original polar code decoder is the successive cancellation (SC) decoder, described in \cite{5075875}. The decoder estimates the input vector bits $\hat{u}_i$ sequentially from $i = 0$ to $N-1$ given the vector $\mathbf{y} \in \mathbb{R}^N$ of noisy real symbols received from the channel and previously decided bits $\hat{\mathbf{u}}_0^{i-1} = (\hat{u}_0, \dots, \hat{u}_{i-1})$. Decoding operates as a depth-first search on a binary tree. The soft information is propagated recursively down the polar decoding tree using two core node functions. The upper node operation is termed the $f$-operation. This operation combines the incoming soft information values from two constituent sub trees. The lower node operation is the $g$-operation, which uses the bit estimate $\hat{u}_{\text{upper}}$ from the upper branch to update the lower branch soft information. 

At each leaf node $i$, a hard decision is made using the soft information. Decisions are made sequentially, without any backtracking. This means that an early wrong decision on subchannel $i$ propagates through subsequent $g$-operations. This can degrade all decisions for subchannels that follow $i$.

\subsubsection{Successive Cancellation List (SCL) Decoding} \label{Polar SCL}
Successive cancellation list (SCL) decoding, outlined in \cite{7055304}, tracks up to $L$ candidate paths at each decoding step. When reaching an information bit $i \in \mathcal{I}$, each active path $l \in \{1, \dots, L\}$ forks into two hypotheses ($\hat{u}_i = 0$ and $\hat{u}_i = 1$), creating up to $2L$ candidate paths. Each path maintains a scalar path metric representing its cumulative reliability. For frozen positions $i \in \mathcal{F}$, the decoded bit is forced to $\hat{u}=0$, and the path metrics are updated conditionally without path splitting. If the number of active paths exceeds $L$, the decoder sorts all $2L$ candidates by their path metrics and keeps only the $L$ paths with the best metrics. At step $i=N-1$, the path with the optimal path metric is selected. This decoding algorithm is known to improve error rate performance by minimizing the propagation of wrong decisions through subsequent $g$-operations. 

\subsubsection{CRC Aided Successive Cancellation List (CASCL) Decoding} \label{Polar CASCL}
For short to moderate block lengths, polar codes under SCL decoding remain limited by a relatively small minimum distance $d_{\min}$. Introduced alongside the SCL decoder in \cite{7055304}, the CRC-aided SCL (CASCL) decoder appends a cyclic redundancy check (CRC) to the information bits prior to polar encoding. This creates an outer concatenated code. During CASCL decoding, list processing proceeds identically to standard SCL decoding up to channel $i=N-1$. At channel $i=N-1$, all $L$ surviving path candidates are evaluated against the CRC checksum. Candidates that fail the CRC check are discarded. Among the candidate paths that pass the CRC check, the path with the best path metric is selected as the decoded sequence. By using the CRC as an error detection tool, the CASCL decoder can eliminate invalid codeword candidate paths. This has been shown to significantly increase the effective minimum distance and achieve error performance close to maximum likelihood (ML) decoding. 

\subsection{Code Construction} \label{Polar Code Construction}

Code construction is the process of determining the information set $\mathcal{I}$ for a given block length $N$, code rate $R$, and channel. It involves sorting the $N$ synthetic channels by reliability and selecting the $K$ most reliable ones. Several bodies of work exist for polar code construction. The Bhattacharyya parameter $Z(W_N^{(i)})$ of the $i$-th synthetic bit channel provides a measure of reliability. The exact Bhattacharyya parameters for binary erasure channels were calculated recursively in \cite{5075875}. Density evolution (DE) tracks the probability density functions of log-likelihood ratios (LLRs) through the polar tree \cite{5166430}. Gaussian Approximation (GA) simplifies the DE process by assuming LLR distributions remain Gaussian, resulting in a computationally simpler code construction algorithm \cite{6279525}. In the Monte Carlo method, the reliability of each bit channel under SC decoding are estimated empirically from simulation \cite{5075875}. 


\section{Bombe Codes} \label{AWGN Bombe Implementation}

\begin{figure}[!t]
\centering
    \resizebox{0.5\columnwidth}{!}{%
        \begin{tikzpicture}[every node/.style={font=\large}]

	    \draw[<->][thick] (-0.5,0)--(6.5,0);
            \draw node at (7,0) {I};
		\draw[<->][thick] (3,-3.5)--(3,3.5);
            \draw node at (3,4) {Q};
		
		\draw[fill] (0,3) circle [radius=2pt];
		\draw[fill] (2,3) circle [radius=2pt];
		\draw[fill] (4,3) circle [radius=2pt];
		\draw[fill] (6,3) circle [radius=2pt];
		\draw[fill] (0,1) circle [radius=2pt];
		\draw[fill] (2,1) circle [radius=2pt];
		\draw[fill] (4,1) circle [radius=2pt];
		\draw[fill] (6,1) circle [radius=2pt];
		
		\draw[fill] (0,-1) circle [radius=2pt];
		\draw[fill] (2,-1) circle [radius=2pt];
		\draw[fill] (4,-1) circle [radius=2pt];
		\draw[fill] (6,-1) circle [radius=2pt];
		\draw[fill] (0,-3) circle [radius=2pt];
		\draw[fill] (2,-3) circle [radius=2pt];
		\draw[fill] (4,-3) circle [radius=2pt];
		\draw[fill] (6,-3) circle [radius=2pt];
		
		\draw node at (0,3.5) {$(0,0)$};
		\draw node at (2,3.5) {$(1,0)$};
		\draw node at (0,1.5) {$(0,1)$};
		\draw node at (2,1.5) {$(1,1)$};
		\draw node at (0,-2.5) {$(0,3)$};
		\draw node at (2,-2.5) {$(1,3)$};
		\draw node at (0,-0.5) {$(0,2)$};
		\draw node at (2,-0.5) {$(1,2)$};
		\draw node at (4,3.5) {$(2,0)$};
		\draw node at (6,3.5) {$(3,0)$};
		\draw node at (4,1.5) {$(2,1)$};
		\draw node at (6,1.5) {$(3,1)$};
		\draw node at (4,-2.5) {$(2,3)$};
		\draw node at (6,-2.5) {$(3,3)$};
		\draw node at (4,-0.5) {$(2,2)$};
		\draw node at (6,-0.5) {$(3,2)$};
\end{tikzpicture}%
    }
    \caption{Rits mapped to the 16-QAM constellation for $r=4$. Each element of the codeword maps to a component of a 16-QAM modulation scheme. }
    \label{fig:constellation}
\end{figure}
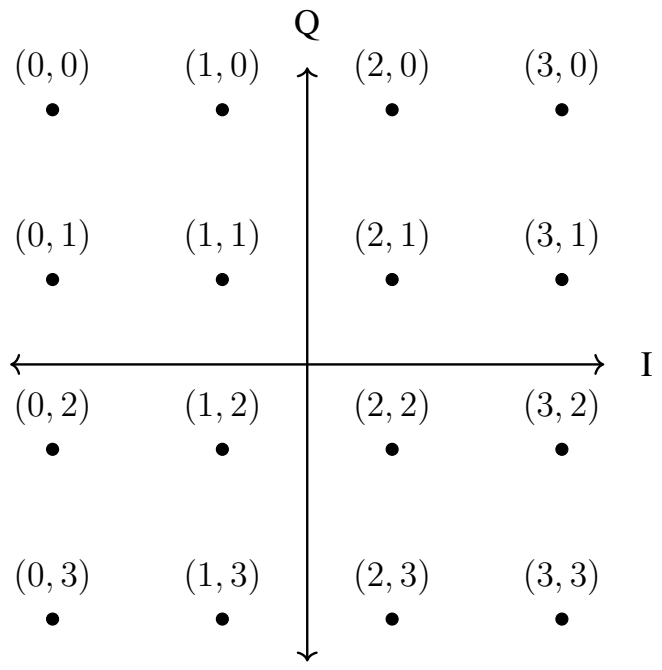

Bombe codes generalize polar codes to dense signal constellations over the cyclic group $\mathbb{Z}/r\mathbb{Z}$, where the modulus $r=2^m$ corresponds to an $r$-ary constellation carrying $m=\log_2 r$ bits per symbol. For instance, each rit may be mapped to a symbol from a one-dimensional pulse-amplitude modulation of order $r$ or from a two-dimensional phase-shift keying of order $r$. Alternatively, pairs of rits may be mapped to orthogonal dimensions of a two-dimensional QAM of order $r^2$, as pictured in Fig. \ref{fig:constellation}.

Rather than redefining the fundamental polar kernel, Bombe codes retain the Kronecker-based generator matrix from (\ref{eq:polar G mat}), except all operations use modulo-$r$ arithmetic. This structure enables \textit{partial freezing}, where individual bit significance levels within a single rit can be frozen or used as information bits independently. Within each rit, $0 \leq s \leq m$ bits can be frozen, with less significant bits being frozen before more significant ones.

\subsection{Bit-to-Symbol Mapping} \label{Bombe bits to symbols}
To maximize the Hamming distance between adjacent constellation points and align rit-level errors with single-bit errors, an inverse Gray mapping is applied. 

Standard Gray coding for $M$-ary modulation, which parallels the $\mathbb{Z}/r\mathbb{Z}$ group structure, is typically performed by XORing a bit vector with its right shifted version. For example, the Gray code for the sequence $\{110\}$ is computed as $\{110\} \oplus \{011\} = \{101\}$. To ensure that rit-level decoding errors translate back into minimal bit errors, we apply the inverse of this mapping. Once the bit sequences have undergone inverse Gray coding, they are converted into their respective group elements in $\mathbb{Z}/r\mathbb{Z}$ and used as the input to the Bombe encoder.

\subsection{Encoding over $\mathbb{Z}/r\mathbb{Z}$} \label{Bombe Encoding}

\subsubsection{Non-Systematic Encoding} \label{Bombe Non Sys}
Let $N_r = 2^n$ denote the block length in rits, corresponding to a total block size of $N_b = N_r \cdot m$ bits. The $N_b$ total bits are partitioned into an information set $\mathcal{I} \subset \{0, 1, \dots, N_b - 1\}$ of size $|\mathcal{I}| = K$ and a frozen set $\mathcal{F} = \{0, 1, \dots, N_b - 1\} \setminus \mathcal{I}$ of size $|\mathcal{F}| = N_b - K$. Here the $j$-th bit within rit $i$ has bit index $mi + j$, where $j=0$ corresponds to the least significant bit and $j=m-1$ to the most significant bit. The code rate is defined as $R = K / N_b$.

Input bit sequences are mapped into $N_r$ group elements $\mathbf{u} = (u_0, u_1, \dots, u_{N_r-1}) \in \mathbb{Z}_r^{N_r}$ using the inverse Gray mapping, with frozen bit positions set to zero. Thus, the $i$-th rit is made up of $m$ bits $(b_{im}, b_{im+1}, \ldots, b_{(i+1)m-1})$, ordered from lowest to highest significance. To freeze $s$ bits, the first $s$ bits $b_{im}, \ldots, b_{im+s-1}$ are set to zero. The non-systematic codeword $\mathbf{x} = (x_0, x_1, \dots, x_{N_r-1}) \in \mathbb{Z}_r^{N_r}$ is generated via row-vector matrix multiplication over $\mathbb{Z}/r\mathbb{Z}$:
\begin{equation}
    \mathbf{x} = \mathbf{u} \mathbf{G}_{N_r} \pmod r,
    \label{eq: bombe non sys encode}
\end{equation}
where $\mathbf{G}_{N_r} = \mathbf{F}^{\otimes n}$ uses the same lower-triangular kernel matrix $\mathbf{F}$ as stated in Equation \eqref{eq: polar F mat}.

\subsubsection{Systematic Encoding} \label{Bombe Sys}

To systematically encode a Bombe codeword, a similar algorithm to what is outlined in Section \ref{Polar Sys Encoding} is followed for each successive bit significance level, starting from the least significant bit. Since the carries from the binary addition in Equation~\ref{eq: information} propagate strictly from lower to higher significance, and the submatrix of $\mathbf{G}_{N_r}$ corresponding to the information bits at each level inherits a lower unitriangular structure, the existence and uniqueness of a systematically encoded $\mathbf{u}$ is guaranteed by induction on the bit significance. This induction holds because the partial bit-freezing respects the order of bit significance (see discussion around Equation~\ref{eq:possible_rits}), ensuring that all lower bit levels and their resulting carry contributions are fully determined before solving each successive significance level.

\subsection{AWGN Demodulation} \label{Bombe Demodulation}
The input for the Bombe decoder is $N_{r}$ probability distributions, one for each noisy rit received under AWGN. The probabilities in these distributions are a function of the distance from a given received rit $y_j$ to each constellation point $\phi(c)$ for $c \in \mathbb{Z}/r\mathbb{Z}$. That is, we consider the probability that a received rit was originally sent as each possible rit $\{0,1,...r-1\}$. We calculate these probabilities by
\begin{equation}
        p_j(c) = \frac{\exp\left( -\frac{1}{2\sigma^2} |y_j - \phi(c)|^2 \right)}{\sum_{k=0}^{r-1} \exp\left( -\frac{1}{2\sigma^2} |y_j - \phi(k)|^2 \right)}, \quad c \in \mathbb{Z}/r\mathbb{Z},
   \label{eq: bombe demod}
\end{equation}
where $y_j$ is the received signal at symbol index $j \in \{0, \dots, N_r-1\}$ and $\sigma^2$ is the channel noise variance. The result is an $N_{r} \times r$ array. 

\subsection{Decoding Algorithms over $\mathbb{Z}/r\mathbb{Z}$} \label{Bombe Decoding}

\subsubsection{Successive Cancellation Decoding} \label{Bombe SC}
The SC decoder for Bombe codes follows the same recursive structure as the binary SC decoder algorithm originally proposed in \cite{5075875}. However, because the codes operate over $\mathbb{Z}/r\mathbb{Z}$, the standard bit level $f$ and $g$ operations are re-derived to propagate rit based PMFs through the decoder. We also redefine the hard decision rule based on the rits and partial freezing. 

The following $f$-operation represents the non-binary extension of the $f$-operation in polar codes. Given two independent PMFs $\mathbf{p}$ and $\mathbf{q}$, the upper function performs a circular convolution between the first distribution and the circular reversal of the second in $\mathbb{Z}/r\mathbb{Z}$: 
\begin{equation}
    f(\mathbf{p},\mathbf{q})=\mathbf{p}\circledast_r\text{CircRev}(\mathbf{q})
    \label{eq: bombe upper}
\end{equation} 
where $\text{CircRev}({\mathbf{q}})_k=q_{(-k \bmod r)}$.

At the leaf nodes of the SC decoding tree, a hard decision is made to estimate the sent symbol value $\hat{u} \in \mathbb{Z}/r\mathbb{Z}$. This estimate is derived using an ML approach, selecting the index of the maximum probability within the PMF. 
The PMFs must be ordered by rit values, in order to simply take the index in this function. Additionally, this decision must respect the constraints imposed by the frozen set $\mathcal{F}$. The available search space $\mathcal{C}_j \subseteq \mathbb{Z}/r \mathbb{Z}$ for the hard decision at symbol $j$ is restricted based on the number of frozen bits within the symbol. Only multiples of $2^s$ are considered as possible indices when the least significant $s$ bits are frozen:
\begin{equation}
    C_j = \{k 2^{s} \mid 0\leq k \leq 2^{m-s}-1\}. \label{eq:possible_rits}
\end{equation}
In particular, when no bits are frozen, all $r$ indices are candidates for $\hat{u}$: $\mathcal{C}_j = \{0, 1, \dots, r-1\}$. If all $m$ bits are frozen, the symbol is considered fully frozen and is hard decided as a zero, since $\mathcal{C}_j = \{0\}$. Given a probability distribution $\mathbf{p}$, we write the hard decision function as
\begin{align}
    \text{HD}(\mathbf{p} \text{ reduced by } \mathcal{F})=\arg \max_{c \in \mathcal{C}_j} p(c).
    \label{eq: bombe hd}
\end{align}

The following $g$-operation represents the non-binary extension of the $g$-operation in polar codes. It utilizes the PMFs $\mathbf{p}$ and $\mathbf{q}$ alongside the hard-decided value $\hat{u}$ from the corresponding upper branch to propagate information down the decoding tree. We derive the lower function as a component-wise multiplication between the first distribution, which has been rotated left by the value of the approximated non-binary symbol and the second distribution, which remains un-rotated. We define the lower function as
\begin{equation}
    \text{g}(\mathbf{p}, \mathbf{q}, \hat{u})= (L_{\hat{u}} \mathbf{p})\odot \mathbf{q}, \label{eq: bombe lower}
\end{equation}

\noindent where $L_{\hat{u}}$ denotes a cyclic left rotation of the distribution $\mathbf{p}$ by $\hat{u}$ positions, and $\odot$ represents the Hadamard product. This operation aligns the first distribution with the second based on the previously decided symbol. Note that we must re-normalize after the lower function, since our probabilities will no longer sum to one.

\subsubsection{Successive Cancellation List (SCL) Decoding} \label{Bombe SCL}
To prevent error propagation under SC decoding, SCL decoding for a Bombe code maintains up to $L$ candidate paths concurrently through the decoding tree. At each leaf node $j \in \{0, \dots, N_r - 1\}$, every active path $l \in \{1, \dots, L\}$ branches across all valid possible rits in the candidate set $\mathcal{C}_j \subseteq \mathbb{Z}/r \mathbb{Z}$ determined by partial freezing (\ref{eq:possible_rits}). For $s$ frozen bits, a branch is created for each multiple of $2^s$, resulting in $|\mathcal{C}_j|=r/2^s$ branches, corresponding to each symbol hypothesis $c \in \mathcal{C}_j$. For instance, when no bits are frozen, the path forks into $r$ candidate branches and $c \in \{0, 1, \dots, r-1\}$. In contrast, if all $m$ bits are frozen, no branching occurs and the only possible symbol is zero. 

Each candidate branch has a path metric that is accumulated throughout the decoding process, based on the symbol hypothesis. If $c$ is not the most likely candidate, a penalty is added to that branch's path metric, based on the corresponding soft information. If the branch is for the most likely symbol hypothesis, no penalty is added. When the total number of candidate paths across all branches exceeds $L$, the decoder sorts the candidates by their path metrics and only keeps the $L$ paths with the least accumulated penalty. SCL decoding completes at step $j=N_r - 1$, selecting the path with the overall smallest accumulated penalty as the decoded output. 

\subsubsection{CRC Aided Successive Cancellation List (CASCL) Decoding} \label{Bombe CASCL}
To improve the minimum distance and the finite-length frame error rate, CASCL decoding appends an outer CRC to the information bits before inverse Gray mapping and non binary symbol conversion. During CASCL decoding, path branching and metric updates proceed as described in \ref{Bombe SCL}. At the final leaf node, all $L$ surviving candidate paths are converted back to bit sequences. A bit-level CRC checksum is then executed on each path. The final selected decoded path is chosen as described in \ref{Polar CASCL}. 

\subsection{Code Construction} \label{Bombe Code Construction}

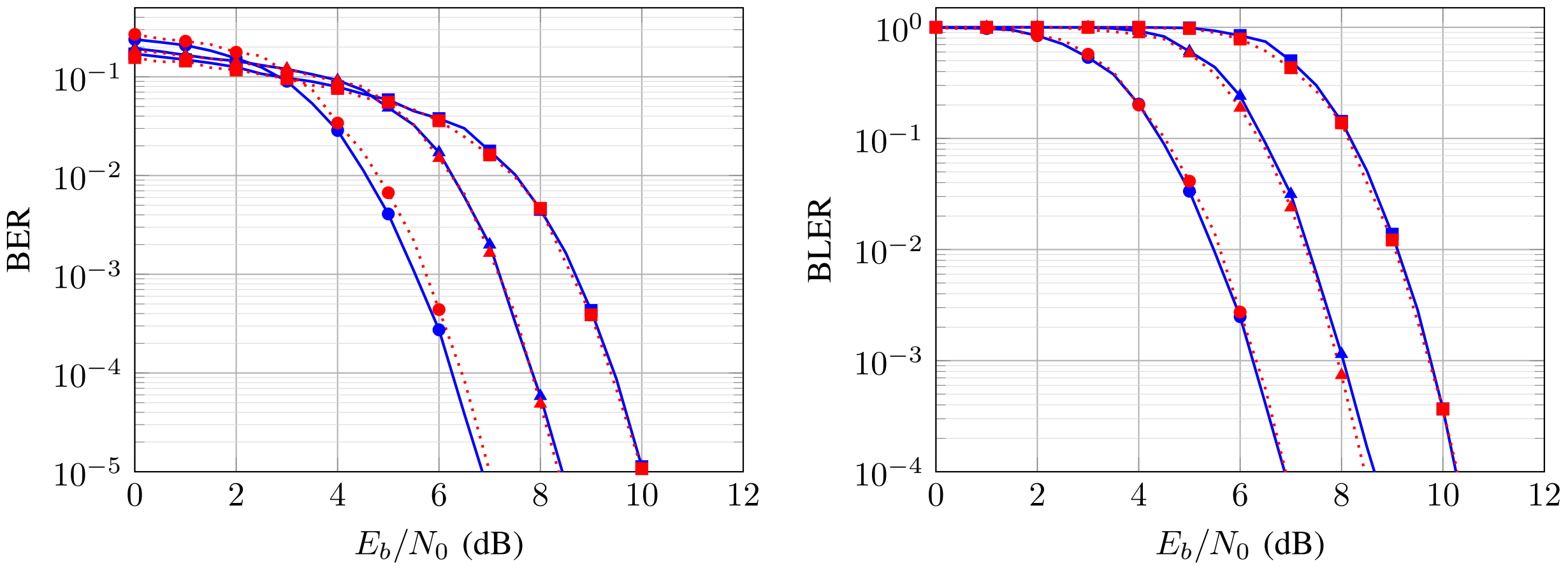
\begin{figure*}[!t]
    \centering
    \begin{tikzpicture}
\begin{axis}[
    scale = 0.75,
    name = ber128_r4_awgn,
    xlabel={$E_b/N_0$ (dB)},
    ylabel={BER},
    xmin=0, xmax=12,
    ymin=1e-5, ymax=0.5,
    ymode=log,
    mark repeat={2.5},
    grid=both,
    grid style={line width=0.2pt, draw=gray!30},
    major grid style={line width=0.4pt, draw=gray!60},
    width=10cm,
    height=8cm,
    mark size=1.5pt,
    legend style = {empty legend}
]

\addplot[
    color=blue,
    mark=*,
    thick,
] coordinates {
    (0, {0.2390625})
(0.5, {0.22421875})
(1, {0.2088107638888889})
(1.5, {0.1838107638888889})
(2, {0.1541232638888889})
(2.5, {0.12458881578947369})
(3, {0.09014423076923077})
(3.5, {0.05365625})
(4, {0.028601371951219513})
(4.5, {0.011418968023255814})
(5, {0.004085990888382688})
(5.5, {0.001091314448441247})
(6, {0.0002739232635729451})
(6.5, {3.857511690268821e-5})
(7, {5.778913125641164e-6})
(7.5, {6.998835393790473e-7})
};

\addplot[
    color=blue,
    mark=triangle*,
    thick,
] coordinates {
    (0, {0.19325810185185185})
(0.5, {0.18078703703703702})
(1, {0.1660011574074074})
(1.5, {0.1528935185185185})
(2, {0.14464699074074075})
(2.5, {0.1310763888888889})
(3, {0.1197337962962963})
(3.5, {0.10590277777777778})
(4, {0.09227430555555556})
(4.5, {0.07326388888888889})
(5, {0.04868421052631579})
(5.5, {0.03259469696969697})
(6, {0.01716209349593496})
(6.5, {0.006103286384976526})
(7, {0.0019968161683277964})
(7.5, {0.0003266953464705338})
(8, {5.830122698321792e-5})
(8.5, {7.615966635055625e-6})
(9, {1.1898020169443805e-6})
(9.5, {8.99850264915918e-8})

};

\addplot[
    color=blue,
    mark=square*,
    thick,
] coordinates {
 (0, {0.17074363992172212})
(0.5, {0.15962837837837837})
(1, {0.14904761904761904})
(1.5, {0.13778659611992947})
(2, {0.12541528239202657})
(2.5, {0.10722954230235783})
(3, {0.09748376623376623})
(3.5, {0.08943704600484262})
(4, {0.07923228346456693})
(4.5, {0.06711210974456007})
(5, {0.05855481727574751})
(5.5, {0.045054312047399604})
(6, {0.0377172732210755})
(6.5, {0.03005226480836237})
(7, {0.017724867724867723})
(7.5, {0.010231249049140422})
(8, {0.00454216340001347})
(8.5, {0.0016504376231204648})
(9, {0.00042981915996888776})
(9.5, {8.68398867633896e-5})
(10, {1.1247704445774477e-5})
(10.5, {8.299861890298146e-7})
};

\addplot[
    color=red,
    mark=*,
    mark options = solid,
    dotted,
    thick,
] coordinates {
    (0, {0.2689732142857143})
(0.5, {0.24308035714285714})
(1, {0.2294642857142857})
(1.5, {0.21238839285714287})
(2, {0.17734375})
(2.5, {0.16238839285714285})
(3, {0.10916193181818182})
(3.5, {0.07361111111111111})
(4, {0.03403072033898305})
(4.5, {0.01739783653846154})
(5, {0.006697280534351145})
(5.5, {0.002205528846153846})
(6, {0.0004390937171398528})
(6.5, {8.465306877002711e-5})
(7, {9.99672995855578e-6})
(7.5, {5.399861763538853e-7})   
};

\addplot[
    color=red,
    mark=triangle*,
    mark options = solid,
    dotted,
    thick,
] coordinates {
    (0, {0.18377976190476192})
(0.5, {0.17566964285714284})
(1, {0.1617559523809524})
(1.5, {0.15282738095238096})
(2, {0.1402529761904762})
(2.5, {0.12976190476190477})
(3, {0.1209077380952381})
(3.5, {0.101875})
(4, {0.09031862745098039})
(4.5, {0.07962962962962963})
(5, {0.05320216049382716})
(5.5, {0.03293650793650794})
(6, {0.015018459915611815})
(6.5, {0.00651183970856102})
(7, {0.0016442451420029896})
(7.5, {0.00040252196942337787})
(8, {4.880287516806288e-5})
(8.5, {5.349952860852725e-6})
(9, {3.799732498832082e-7})   
};

\addplot[
    color=red,
    mark=square*,
    mark options = solid,
    dotted,
    thick,
] coordinates {
    (0, {0.15668202764976957})
(0.5, {0.1413265306122449})
(1, {0.1446687370600414})
(1.5, {0.12366071428571429})
(2, {0.11748693379790941})
(2.5, {0.10560675883256529})
(3, {0.0957871012482663})
(3.5, {0.08195970695970696})
(4, {0.07621428571428572})
(4.5, {0.061799719887955185})
(5, {0.05525210084033613})
(5.5, {0.046607142857142854})
(6, {0.035919540229885055})
(6.5, {0.024696048632218845})
(7, {0.0161908953722334})
(7.5, {0.009683492394870265})
(8, {0.004653297811059907})
(8.5, {0.0013083551815946182})
(9, {0.00038877369668246446})
(9.5, {6.791432126121351e-5})
(10, {1.0739274785561448e-5})
(10.5, {1.059991859262521e-6})
(11, {3.999969280235928e-8})
};

\end{axis}

\begin{axis}[
    scale = 0.75,
    name = bler128_r4_awgn,
    at={(ber128_r4_awgn.south east)},
    xshift=2cm,
    xlabel={$E_b/N_0$ (dB)},
    ylabel={BLER},
    xmin=0, xmax=12,
    ymin=1e-4, ymax=1.5,
    ymode=log,
    mark repeat={2.5},
    grid=both,
    grid style={line width=0.2pt, draw=gray!30},
    major grid style={line width=0.4pt, draw=gray!60},
    width=10cm,
    height=8cm,
    mark size=1.5pt,
    legend style={empty legend}
]

\addplot[
    color=blue,
    mark=*,
    thick,
] coordinates {
    (0, {0.9972222222222222})
(0.5, {0.9888888888888889})
(1, {0.975})
(1.5, {0.9472222222222222})
(2, {0.8416666666666667})
(2.5, {0.7078947368421052})
(3, {0.5358974358974359})
(3.5, {0.378})
(4, {0.20365853658536584})
(4.5, {0.08895348837209302})
(5, {0.03348519362186788})
(5.5, {0.00947242206235012})
(6, {0.0024871094934789204})
(6.5, {0.00040555814108104516})
(7, {6.344149883915555e-5})
(7.5, {8.958509304051806e-6})
};

\addplot[
    color=blue,
    mark=triangle*,
    thick,
] coordinates {
    (0, {1})
(0.5, {1})
(1, {1})
(1.5, {1})
(2, {1})
(2.5, {0.9972222222222222})
(3, {0.9972222222222222})
(3.5, {0.9777777777777777})
(4, {0.9277777777777778})
(4.5, {0.8277777777777777})
(5, {0.6078947368421053})
(5.5, {0.4381818181818182})
(6, {0.24146341463414633})
(6.5, {0.09061032863849765})
(7, {0.03156146179401993})
(7.5, {0.006189286705523175})
(8, {0.001145415733847035})
(8.5, {0.00016723260627938042})
(9, {2.9755048759886356e-5})
(9.5, {2.8795208477309374e-6})
};

\addplot[
    color=blue,
    mark=square*,
    thick,
] coordinates {
   (0, {1})
(0.5, {1})
(1, {1})
(1.5, {1})
(2, {1})
(2.5, {1})
(3, {1})
(3.5, {1})
(4, {1})
(4.5, {0.9933774834437086})
(5, {0.9883720930232558})
(5.5, {0.9308755760368663})
(6, {0.844106463878327})
(6.5, {0.7439024390243902})
(7, {0.5})
(7.5, {0.30138445154419596})
(8, {0.14238566713814238})
(8.5, {0.05114330598708326})
(9, {0.013747731397459165})
(9.5, {0.0028686434503861287})
(10, {0.0003681066909526192})
(10.5, {2.911951545126289e-5})   
};

\addplot[
    color=red,
    mark=*,
    mark options = solid,
    dotted,
    thick,
] coordinates {
    (0, {0.9928571428571429})
(0.5, {0.9714285714285714})
(1, {0.9857142857142858})
(1.5, {0.9285714285714286})
(2, {0.8428571428571429})
(2.5, {0.7714285714285715})
(3, {0.5727272727272728})
(3.5, {0.3962962962962963})
(4, {0.2})
(4.5, {0.10288461538461538})
(5, {0.04122137404580153})
(5.5, {0.013974358974358975})
(6, {0.002733964248159832})
(6.5, {0.0005570618683756471})
(7, {6.468995030958762e-5})
(7.5, {3.839901698516518e-6})    
};

\addplot[
    color=red,
    mark=triangle*,
    mark options = solid,
    dotted,
    thick,
] coordinates {
  (0, {1})
(0.5, {1})
(1, {1})
(1.5, {1})
(2, {1})
(2.5, {0.9928571428571429})
(3, {0.95})
(3.5, {0.9133333333333333})
(4, {0.8647058823529412})
(4.5, {0.7833333333333333})
(5, {0.5814814814814815})
(5.5, {0.38333333333333336})
(6, {0.18860759493670887})
(6.5, {0.07978142076502732})
(7, {0.02391629297458894})
(7.5, {0.005561574575659083})
(8, {0.0007402154159833341})
(8.5, {8.372729407680447e-5})
(9, {6.719526945303051e-6})
};

\addplot[
    color=red,
    mark=square*,
    mark options = solid,
    dotted,
    thick,
] coordinates {
    (0, {1})
(0.5, {1})
(1, {1})
(1.5, {1})
(2, {1})
(2.5, {1})
(3, {1})
(3.5, {1})
(4, {1})
(4.5, {0.9803921568627451})
(5, {0.9764705882352941})
(5.5, {0.895})
(6, {0.7854406130268199})
(6.5, {0.6117021276595744})
(7, {0.43309859154929575})
(7.5, {0.267223382045929})
(8, {0.1381048387096774})
(8.5, {0.03997723716033575})
(9, {0.012186865267433988})
(9.5, {0.0022647862980428968})
(10, {0.0003668472356079566})
(10.5, {3.807970754784603e-5})
(11, {1.1199913984660598e-6})

};

\end{axis}

\end{tikzpicture}

\vspace{-2em}
    \caption{Comparison of $r=4$ Bombe with bit-interleaved polar on a 16-QAM at bit block size $N_b=128$ for various rates $R$ in BER (left) and BLER (right) over AWGN. See the legend in Fig. \ref{fig:berves_r16_n128}.}
    \label{fig:berves_r4_n128}
\end{figure*}

\begin{figure*}[!t]
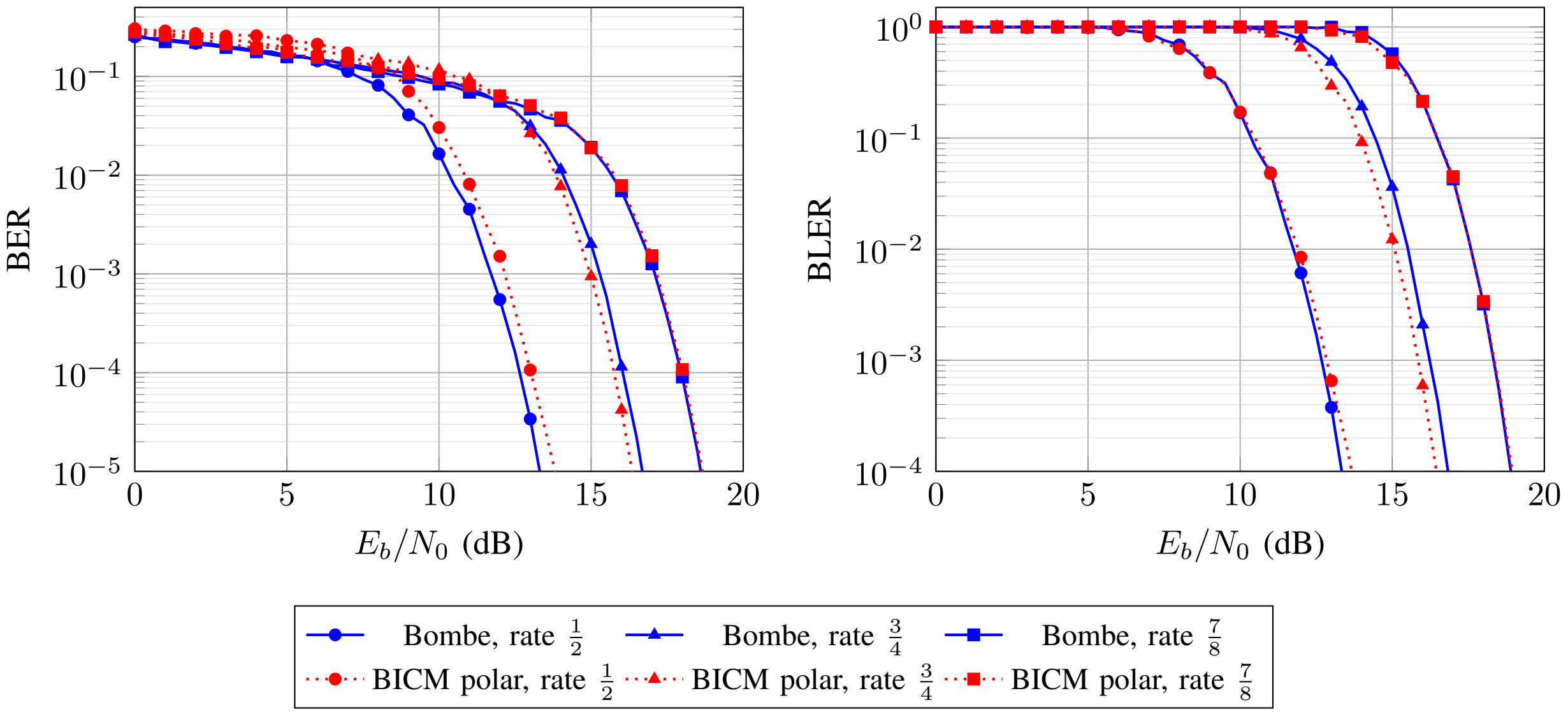

    \centering
    \include{ber128_r16_awgn}
    \caption{Comparison of $r=16$ Bombe with bit-interleaved polar on a 256-QAM at bit block size $N_b=128$ for various rates $R$ in BER (left) and BLER (right) over AWGN.}
    \label{fig:berves_r16_n128}
\end{figure*}

As with polar codes, the problem of code construction involves determining the best subset  $\mathcal{I}$ or $\mathcal{F}$ that optimizes the code's performance. While standard non-binary polar codes typically freeze at the symbol level, the algebraic structure of Bombe codes enables partial freezing. Consequently, construction must be performed at the bit level to fully exploit the polarization gains across the cyclic group $\mathbb{Z}/r \mathbb{Z}$. 

To code construct, we extend the Monte Carlo method discussed in \cite{5075875} to the non-binary symbol structure of Bombe codes. In this approach, the capacity of each bit position within a symbol is evaluated at the leaf nodes of the SC decoding tree using propagated PMFs in Monte Carlo simulations. Within a rit, we assume knowledge of less significant bits when evaluating the capacity of a bit channel. This measurement allows for a quantitative ranking of bit channel reliability. 

\subsection{Computational Complexity}

The standard SC decoder for polar codes has a complexity of $O(N\log N)$ for bit block size $N$ \cite{5075875}. Bombe codes over $\mathbb{Z}/r\mathbb{Z}$ use the same decoding structure with rit rather than single bit symbols, with a rit block size of $N / \log_2 r$. However, the complexity of the $f$ and $g$ operations performed at each decoding step also increases, since they now operate on soft information vectors of length $r$. The $g$-operation (\ref{eq: bombe lower}) is elementwise multiplication with complexity $O(r)$, while the $f$-operation (\ref{eq: bombe upper}) is a circular convolution and requires $O(r \log r)$ operations.

As such, the complexity of Bombe SC decoding for bit block size $N$ is $O((r \log r)(N /\log r)\log(N /\log r)) = O(rN\log(N /\log r))$. In practice, the decoding complexity of a Bombe code relative to a polar code of the same bit block size is a trade-off between the reduced rit block size for SC decoding and the increased complexity of the $f$, $g$ decoder operations.


\section{Numerical Results and Discussion}\label{Results}

In this section, we compare the performance of Bombe codes to the state of the art polar-coded modulations under the AWGN channel. Specifically, we opt to compare to bit-interleaved coded modulation, which adds a channel interleaving block between encoding and modulation. BICM is noteworthy for its ease of implementation due to the separation of coding and modulation as well as its resilience to many channel types. Notably, it closely approaches capacity under AWGN \cite{669123}. The use of polar codes with BICM is well-studied \cite{6600713} and allows polar code construction techniques to be applied straightforwardly \cite{afserTirpanDelicKocaMutlu}. Since BICM is the coded modulation for polar codes specified in the 5G-NR standard, we restrict our comparison to polar codes with BICM.

For this comparison, we simulated BER and BLER curves for $r=4$ and $r=16$ Bombe codes, mapping pairs of rits to orthogonal dimensions of QAMs of order $r^2$. Both configurations were studied at a bit block size $N_b = 128$ at code rates $R=1/2$, $R=3/4$, and $R=7/8$. Thus, the $r=4$ configurations are equivalent to polar codes modulated on a 16-QAM in terms of spectral efficiency, and the $r=16$ configurations are equivalent to binary polar codes modulated on a 256-QAM. The BICM polar codes use the 5G-NR reliability sequence and channel interleaving scheme \cite{bioglio2020design}. The Bombe codes are constructed with the code construction method described in \ref{Bombe Code Construction}. We use systematic versions of both codes and decode with the CASCL-8 decoding algorithm.

The results for the $r=4$, block size $N_b=128$ configurations are shown in Figure \ref{fig:berves_r4_n128} in terms of bit error rate (left) and block error rate (right). As shown, polar and Bombe codes achieve very similar performance across rates in both BER and BLER. However, at $R=1/2$, Bombe codes exhibit approximately $0.25$ dB of gain over polar codes in BER only. Similarly, the results for the $r=16$, block size $N_b=128$ configurations are shown in Figure \ref{fig:berves_r16_n128}. At $R=1/2$, Bombe codes exhibit approximately $0.5$ dB of gain over polar codes in BER only. However, at $R=3/4$, polar codes show approximately $0.25$ dB of gain over Bombe codes in both BER and BLER. At $R=7/8$, in both BER and BLER, the two codes perform identically.

In summary, Bombe and polar codes exhibit comparable behavior across the proposed rates and block sizes. The similarity in performance is especially interesting given the difference in code structure---to achieve the same bit block size as polar codes, Bombe codes use half as many rits but twice as many bits per rit, partially freezing within rit channels. We note that choice of code construction techniques for each scheme may account for slight variations in performance as well.


\section{Future Work} \label{Future Work}
We have demonstrated a new generalization of polar coding to a larger alphabet which preserves many of the benefits of polar codes while remaining competitive with state-of-the-art coding performance. In order to achieve better error rates over a large set of configurations, it is necessary to outline a system for code construction that works across block sizes and $r$-values. The entropic channel reliability construction in this work often suffices. However, we aim to survey other strategies that can further improve performance by tailoring construction to specific decoders and channels. 

A naive implementation of Bombe codes may introduce computational complexity over the current state of the art. While Bombe codes benefit from smaller rit block sizes than comparable polar codes, the $f$ and $g$ operations in Bombe are more complex for larger $r$. To minimize this burden we will explore a variety of optimizations in soft information approximation and collection, tropical (max-plus arithmetic) techniques for handling log-probabilities, and efficient implementations of upper and lower decoding functions.

Other future research avenues are the following. Non-binary equivalent code algorithms that identify simplified nodes in the SC decoding tree will be investigated. An extended version of the two-pass systematic encoding algorithm for polar codes can be developed for Bombe. We aim to present a similar proof of capacity as developed by Ar{\i}kan in his original polar code publication. Finally, this framework could be extended to lattice codes with code symbols in $\Lambda/r\Lambda$ for higher-dimensional lattices $\Lambda$.

\bibliographystyle{IEEEtran}
\bibliography{bibliography}

\end{document}